\documentclass[letterpaper, 10 pt, conference]{ieeeconf}  

\IEEEoverridecommandlockouts                              

\usepackage{amsmath} 
\usepackage{amssymb}  
\usepackage{mathtools}
\usepackage{booktabs}
\usepackage{tabularx}
\usepackage[table]{xcolor}
\usepackage{tcolorbox}
\usepackage{cite}

\newtheorem{theorem}{Theorem}
\newtheorem{lemma}{Lemma}
\definecolor{boxback}{HTML}{F4F6FA}
\definecolor{boxframe}{HTML}{5A6FA3}
\tcolorboxenvironment{lemma}{colback=boxback, colframe=boxframe, boxrule=0.6pt, arc=3pt, left=6pt, right=6pt, top=4pt, bottom=4pt}
\tcolorboxenvironment{theorem}{colback=boxback, colframe=boxframe, boxrule=0.6pt, arc=3pt, left=6pt, right=6pt, top=4pt, bottom=4pt}

\newtheorem{corollary}{Corollary}
\tcolorboxenvironment{corollary}{colback=boxback, colframe=boxframe, boxrule=0.6pt, arc=3pt, left=6pt, right=6pt, top=4pt, bottom=4pt}

\title{\LARGE \bf
{Scalable Lyapunov Analysis via Continuous-Time Riccati Equations}
}

\author{Tristan Shah$^{1}$ and Stas Tiomkin$^{1}$
\thanks{$^{1}$Tristan Shah and Stas Tiomkin are with the Department of Computer
        Science, Texas Tech University, Lubbock, TX 79409, USA.
        {\tt\small trisshah@ttu.edu, stas.tiomkin@ttu.edu}}%
}

\begin{document}

\maketitle
\thispagestyle{empty}
\pagestyle{empty}

\begin{abstract}
Lyapunov exponents characterize the expansion and contraction of perturbations in dynamical systems, with fundamental implications for stability, prediction, estimation, and control. Existing continuous-time methods require maintaining an orthonormal tangent frame through repeated orthogonalization, projection, or specialized integration. We introduce a Riccati-based formulation that directly computes aggregate expansion and contraction rates without tracking such a frame. We prove that coupled Riccati and log-determinant dynamics recover the sums of positive and negative Lyapunov exponents, $\Lambda^+$ and $\Lambda^-$. The method reduces sequential complexity from $O(n)$ to $O(1)$, requires no prior knowledge of the number of positive exponents, and uses standard ODE solvers without orthonormalization or projection. Experiments demonstrate substantially improved scaling and stable long-horizon estimation, whereas unprojected continuous QR suffers from manifold drift and increasing error. These results open the door to scalable Lyapunov analysis of high-dimensional dynamical systems for control, estimation, and learning.
\end{abstract}

\section{Introduction}

Lyapunov exponents (LE) measure how quickly infinitesimal perturbations to the state of a dynamical system grow or decay along its trajectories \cite{oseledets1968multiplicative}. Among their partial sums, the sum of the positive exponents, $\Lambda^+$, is especially important. It is the standard quantitative signature of chaos~\cite{eckmann1985ergodic}. By Pesin's formula~\cite{pesin1977characteristic,ledrappier1985metric} it equals the Kolmogorov-Sinai entropy (KSE)~\cite{Kolmogorov1958,Sinai1959} for systems with a physical (SRB) invariant measure~\cite{young2002srb}.
$\Lambda^+$ is therefore the rate at which a system produces information. Equivalently, it is the rate at which an observer's knowledge of its state is lost~\cite{shaw1981strange}. Its complement, $\Lambda^-$, the sum of the negative exponents, is the rate at which perturbations are damped along contracting directions, and therefore the rate at which the system dissipates information.

The information-production rate $\Lambda^+$ is directly consequential for an agent's capability to perform control and estimation. For linear systems, the data-rate theorem states that the minimum channel capacity needed to stabilize a plant over a digital link equals the sum of the growth rates of its unstable modes~\cite{tatikonda_2004, nair2004stabilizability}, which is the linear counterpart of $\Lambda^+$. Notions of feedback entropy extend this result to nonlinear systems~\cite{nair_2004}. An optimal feedback controller regulates the unstable modes of the system, preventing perturbations along them from growing without bound. Shah and Tiomkin~\cite{shah2026controllable} proved that, over any horizon, the sum of the positive finite-time Lyapunov exponents of the closed-loop system is no greater than that of the open-loop system. Estimation follows the same pattern. An agent's uncertainty about the state grows exponentially if it is propagated through the dynamics without correction: the volume of the uncertainty ellipsoid grows at rate $\Lambda^+$. An optimal filter~\cite{kalman1960general} counteracts this by using measurements to reduce uncertainty along the unstable directions, regulating the loss of information over time. Indeed, for chaotic models the filter's error covariance concentrates on the unstable subspace~\cite{bocquet2017degenerate}. Estimating $\Lambda^+$ reliably and cheaply is therefore useful both for characterizing a system and for designing the controllers and estimators that act on it.

The standard approach to computing Lyapunov exponents propagates an orthonormal frame of tangent vectors along the trajectory \cite{benettin1980lyapunov,shimada1979numerical}. The frame is periodically re-orthonormalized by QR decomposition or Gram-Schmidt, and the exponents are the time-averaged logarithms of the diagonal of the triangular factor~\cite{wolf1985determining, sandri1996numerical, shaw1981strange}. Continuous-time variants replace the discrete re-orthonormalization with a differential equation for the orthogonal factor~\cite{dieci_1997}. When used for the estimation of $\Lambda^+$ or $\Lambda^-$, these methods have two drawbacks. First, they return individual exponents. Obtaining a partial sum therefore requires either propagating a full $n$-dimensional frame or knowing the dimension of the unstable (or stable) subspace in advance~\cite{dieci1995computation}. Second, orthonormalization is inherently sequential across the columns of the frame, which limits parallelism on modern hardware. In the continuous-time variants this cost reappears in another form: the frame drifts off the Stiefel manifold~\cite{edelman1998geometry} unless the solver is specially built to preserve orthogonality or the frame is periodically projected back onto the manifold.

\begin{table}
\caption{Comparison of methods ($n$ is the system dimension).}
\label{tab:complexity}
\centering
\begin{tabularx}{\columnwidth}{l*{3}{>{\centering\arraybackslash}X}}
\toprule
Method & Complexity & Sequential & \\
       & per Step   & Operations & Stability   \\
\midrule
\rowcolor{gray!15}
\textbf{Continuous Riccati (ours)} & $O(n^3)$ & $O(1)$ & \checkmark \\
Discrete Riccati                   & $O(n^3)$ & $O(n)$ & \checkmark \\
Continuous QR:                     &          &        &            \\
\quad not projected        & $O(n^3)$ & $O(1)$ & $\times$   \\
\quad projected            & $O(n^3)$ & $O(n)$ & \checkmark \\
Discrete QR                        & $O(n^3)$ & $O(n)$ & \checkmark \\
\bottomrule
\end{tabularx}
\end{table}

In this paper we take a different route, starting from the Riccati equations of optimal control and estimation~\cite{todorov2005generalized,todorov2008_general,tassa2012synthesis}. These equations already track $\Lambda^+$: prior work showed that the $\ln\det$ of a covariance propagated through the linearized dynamics grows at rate $2\Lambda^+$, and that it can be computed stably through a Riccati recursion~\cite{shah2026controllable,shah2026bellmanmeetslyapunovunsupervised}. We derive the continuous-time counterpart of this recursion and show that it also tracks $\Lambda^-$, splitting the LE spectrum into its expanding and contracting parts at no additional cost.

Our resulting ordinary differential equation (ODE) is efficient and stable by construction. Its right-hand side uses only matrix products and traces, so each step requires $O(1)$ sequential operations, compared with $O(n)$ for existing methods. In square-root form, the Riccati solution remains symmetric positive semidefinite for any real factor, so there is no manifold to drift from, and the system can be integrated alongside the dynamics with any off-the-shelf solver. Finally, it returns $\Lambda^+$ and $\Lambda^-$ directly as scalars, without requiring the number of positive or negative exponents to be known beforehand.

\textbf{Our contributions are as follows:}



\begin{enumerate}
    \item A continuous-time Riccati ODE that yields $\Lambda^+$, and $\Lambda^-$ at no additional cost (Theorem~\ref{thm:riccati}, Corollary~\ref{cor:splitting}).
    \item A reduction to $O(1)$ sequential operations per step, since our continuous-time form requires no matrix inversions, determinants, or QR decompositions.
    \item A square-root form that is stable without projection, unlike continuous QR (Corollary~\ref{cor:square-root}).
    \item Experiments confirming accuracy, long-horizon stability, and near-constant runtime in system dimension.
\end{enumerate}

\section{NOTATION}

Consider the flow $\dot x = f(x)$ on $\mathbb{R}^n$ with Jacobian $J(x) = \partial f / \partial x$. Along a trajectory $x(t)$, let $\Phi(t, s)$ be the state transition matrix of the linearization $\dot\delta = J(x(t))\delta$. The Lyapunov exponents (LE) $\lambda_1 \geq \dots \geq \lambda_n$ are the asymptotic logarithmic growth rates of the singular values of $\Phi$. We denote three partial sums of the spectrum:
\begin{equation*}
    \Lambda^+ = \sum_{\lambda_i > 0} \lambda_i, \qquad \Lambda = \sum_i \lambda_i, \qquad \Lambda^- = \sum_{\lambda_i < 0} \lambda_i.
\end{equation*}
In discrete time, $x_{k+1} = F(x_k)$ advances the state by a step $\Delta t$, and $A_k$ is the Jacobian of $F$ at $x_k$. In continuous time we write $J$ for $J(x(t))$ and suppress the time argument where it is clear.

\section{BACKGROUND}\label{sec:background}

Prior work~\cite{shah2026controllable} showed that for the backward Lyapunov equation in discrete time:
\begin{equation}
    P_k = Q_k + A_k^\top P_{k+1} A_k, \qquad P_K = Q_K, \label{eq:backward-lyapunov-equation}
\end{equation}
with $Q_k$ positive definite and bounded is directly related to $\Lambda^+$ through its time averaged $\ln\det$:
\begin{equation}
    \lim_{K\to\infty} \frac{1}{2K\Delta t} \ln\det P_0 = \Lambda^+. \label{eq:lyapunov-limit}
\end{equation}
Consistent with the duality between control and estimation~\cite{todorov2008_general}, the same limit holds for $\ln\det\Sigma_K$~\cite{shah2026bellmanmeetslyapunovunsupervised}, where the state uncertainty covariance $\Sigma_k$ evolves according to the forward Lyapunov equation:
\begin{equation}
    \Sigma_{k+1} = W_{k+1} + A_k \Sigma_k A_k^\top, \qquad \Sigma_0 = W_0. \label{eq:forward-lyapunov-equation}
\end{equation}
The forward form is more convenient as a tool for estimating $\Lambda^+$ because it is propagated along with $x_k$, rather than requiring a forward pass followed by a backward one.

Propagating $\Sigma_k$ directly is numerically unstable, since its eigenvalues grow exponentially \cite{shah2026controllable}. Instead, we propagate $h_k = \ln\det\Sigma_k$ and the information matrix $S_k = \Sigma_k^{-1}$. Let $M_k = S_k + A_k^\top W_{k+1}^{-1} A_k$. Factoring out $W_{k+1}$ and applying Sylvester's determinant identity,
\begin{equation*}
    \begin{aligned}
        \ln\det\Sigma_{k+1} &= \ln\det(W_{k+1} + A_k\Sigma_k A_k^\top) \\
        &= \ln\det W_{k+1} + \ln\det\Sigma_k + \ln\det M_k.
    \end{aligned}
\end{equation*}
Applying the Woodbury identity \cite{petersen2008matrix} to the information matrix $S_{k+1} = (W_{k+1} + A_k\Sigma_k A_k^\top)^{-1}$ gives the stable $\ln$ domain recursion:
\begin{equation}
    \begin{aligned}
        h_{k+1} &= h_k + \ln\det W_{k+1} + \ln\det M_k, \\
        S_{k+1} &= W_{k+1}^{-1} - W_{k+1}^{-1} A_k M_k^{-1} A_k^\top W_{k+1}^{-1},
    \end{aligned} \label{eq:forward-log-domain}
\end{equation}
with $h_0 = \ln\det W_0$ and $S_0 = W_0^{-1}$. This generalizes the recursion of~\cite{shah2026controllable} to arbitrary $W_k$.

\section{METHOD}\label{sec:method}

In this section we derive a continuous-time version of Equation~\eqref{eq:forward-log-domain} that we formally state in Lemma~\ref{lem:riccati}. We prove that our continuous time variant still converges to $\Lambda^+$ in Theorem~\ref{thm:riccati}. We derive a more numerically stable square-root form in Corollary~\ref{cor:square-root}. Finally, we provide new insight that our Riccati-based ODE naturally splits the LE spectrum into its positive and negative sums in Corollary~\ref{cor:splitting}.

\subsection{Continuous-Time Lyapunov Equation}

For a flow, the first-order step map $F(x) = x + f(x)\Delta t$ has a Jacobian $A_k = \mathbf{I} + J(x_k)\Delta t$. Setting $W_{k+1} = W(k\Delta t)\Delta t$, so that noise enters at rate $W$ per unit time $\Delta t$, Equation~\eqref{eq:forward-lyapunov-equation} gives:
\begin{equation*}
    \Sigma_{k+1} - \Sigma_k = (W + J\Sigma_k + \Sigma_k J^\top)\Delta t + O(\Delta t^2),
\end{equation*}
where $J = J(x_k)$ and $W = W(k\Delta t)$. With $\Sigma_k = \Sigma(k\Delta t)$ and $\Delta t \to 0$,
\begin{equation}
    \dot\Sigma = W + J\Sigma + \Sigma J^\top. \label{eq:continuous-forward-lyapunov}
\end{equation}

\subsection{Riccati Differential Equation}

We now present our Riccati-based differential equation which calculates $\Lambda^+$. Our differential equation in Lemma~\ref{lem:riccati} involves only traces and matrix multiplication which run in $O(1)$ sequential operations on GPUs~\cite{leighton2014introduction, pacheco2011introduction}.
\begin{lemma}\label{lem:riccati}
Let $S = \Sigma^{-1}$ be the information matrix and $h = \ln\det\Sigma$, where $\Sigma$ solves Equation~\eqref{eq:continuous-forward-lyapunov}. Then:
\begin{align}
    \dot h &= \mathrm{tr}(SW) + 2\mathrm{tr}(J), \label{eq:entropy-ode} \\
    \dot S &= -SWS - SJ - J^\top S. \label{eq:info-ode}
\end{align}
\end{lemma}
\begin{proof}
By Jacobi's formula $\dot h = \mathrm{tr}(S\dot\Sigma)$, and differentiating $\Sigma S = \mathbf{I}$ gives $\dot S = -S\dot\Sigma S$. Substituting Equation~\eqref{eq:continuous-forward-lyapunov} and using the cyclic property of traces $\mathrm{tr}(SJ\Sigma) = \mathrm{tr}(S\Sigma J^\top) = \mathrm{tr}(J)$ and canceling inverses gives Equations~\eqref{eq:entropy-ode} and~\eqref{eq:info-ode}.
\end{proof}

Equation~\eqref{eq:info-ode} is a Riccati differential equation which governs the information matrix \cite{todorov2008_general}. Unlike $\Sigma$, $S$ remains bounded, so the system can be integrated over long horizons.

\begin{theorem}\label{thm:riccati}
Let $W$ be uniformly positive definite and bounded, $J$ bounded along the trajectory, and $\Sigma(0)$ positive definite. The solution of Equations~\eqref{eq:entropy-ode} and~\eqref{eq:info-ode} with $h(0) = \ln\det\Sigma(0)$ and $S(0) = \Sigma(0)^{-1}$ satisfies:
\begin{equation}
    \lim_{t\to\infty} \frac{h(t)}{2t} = \Lambda^+. \label{eq:riccati-limit}
\end{equation}
\end{theorem}
\begin{proof}
By construction, $h(t) = \ln\det\Sigma(t)$, where $\Sigma$ solves Equation~\eqref{eq:continuous-forward-lyapunov}. For some time $s \leq t$, the solution of Equation~\eqref{eq:continuous-forward-lyapunov} is:
\begin{equation*}
    \Sigma(t) = \int_s^t \Phi(t, r)W(r)\Phi(t, r)^\top dr + \Phi(t, s)\Sigma(s)\Phi(t, s)^\top.
\end{equation*}
Fix $\tau > 0$ and let $\bar\Sigma_k = \Sigma(k\tau)$. Taking $s = k\tau$ and $t = (k+1)\tau$ gives:
\begin{equation*}
    \bar\Sigma_{k+1} = \bar W_{k+1} + \bar A_k\bar\Sigma_k \bar A_k^\top,
\end{equation*}
where $\bar A_k = \Phi((k+1)\tau, k\tau)$ is the Jacobian of the time-$\tau$ flow map at $x(k\tau)$ and:
\begin{equation*}
    \bar W_{k+1} = \int_{k\tau}^{(k+1)\tau} \Phi((k+1)\tau, r)W(r)\Phi((k+1)\tau, r)^\top dr.
\end{equation*}
This is Equation~\eqref{eq:forward-lyapunov-equation} with step $\tau$, and $\bar W_{k+1}$ is positive definite and bounded. Equation~\eqref{eq:lyapunov-limit} therefore gives:
\begin{equation*}
    \lim_{K\to\infty} \frac{1}{2K\tau}\ln\det\bar\Sigma_K = \Lambda^+.
\end{equation*}
Since $\dot h$ is bounded for $\tau \leq t$, $h$ changes by a bounded amount between steps, so the limit extends to continuous $t$.
\end{proof}

\subsection{Square-Root Form}

Directly solving the equations in Lemma~\ref{lem:riccati} is possible, however, numerical errors can cause $S$ to drift out of the positive semi-definite cone. Following the square-root approach long used in Kalman filtering~\cite{kaminski1971discrete, morf1975square} we instead propagate a square-root factor $B$ with $S = BB^\top$, guaranteeing that $S$ remains symmetric and positive semi-definite.

\begin{corollary}\label{cor:square-root}
Let $h$ and $B$ be governed by:
\begin{equation}
    \begin{aligned}
        \dot h &= \mathrm{tr}(B^\top W B) + 2\mathrm{tr}(J), \\
        \dot B &= -\left(\frac{1}{2}BB^\top W + J^\top\right)B,
    \end{aligned} \label{eq:square-root-ode}
\end{equation}
with $h(0) = \ln\det\Sigma(0)$ and $B(0)B(0)^\top = \Sigma(0)^{-1}$. Then $S = BB^\top$ solves Equation~\eqref{eq:info-ode}, and under the conditions of Theorem~\ref{thm:riccati}, $\lim_{t\to\infty} h(t)/2t = \Lambda^+$.
\end{corollary}
\begin{proof}
With $\dot B = GB$, we have $\dot S = GS + SG^\top$. Splitting $-SWS$ equally between the two terms and assigning $-J^\top S$ and $-SJ$ to one each gives $G = -\frac{1}{2}SW - J^\top$, which recovers Equation~\eqref{eq:info-ode}. Since $\mathrm{tr}(SW) = \mathrm{tr}(B^\top W B)$, $h$ solves Equation~\eqref{eq:entropy-ode}, and Theorem~\ref{thm:riccati} applies.
\end{proof}

We integrate Equation~\eqref{eq:square-root-ode} alongside the original dynamical system $\dot x = f(x)$ with $W = \mathbf{I}$ and initial condition $B(0) = \mathbf{I}$, so that $h(0) = 0$.

\subsection{Splitting of Positive and Negative Lyapunov Exponents}

We now show that our Riccati ODE in Equation \eqref{eq:square-root-ode} provides a mechanism for naturally splitting the LE spectrum into its positive and negative sums.

\begin{corollary}\label{cor:splitting}
Under the conditions of Theorem~\ref{thm:riccati}, the solution $h$ decomposes into:
\begin{equation*}
    \lim_{t\to \infty}\frac{h(t)}{2t} = \Lambda - \Lambda^-
\end{equation*}
which separates the spectrum into the sum of all exponents and the sum of the negative exponents.
\end{corollary}
\begin{proof}
Integrating Equation~\eqref{eq:entropy-ode} from $0$ to $t$ and dividing by $2t$,
\begin{equation*}
    \frac{h(t)}{2t} = \frac{h(0)}{2t} + \frac{1}{t}\int_0^t \mathrm{tr}(J)ds + \frac{1}{2t}\int_0^t \mathrm{tr}(SW)ds.
\end{equation*}
The first term vanishes as $t \to \infty$. By Liouville's formula~\cite{hartman2002ordinary}, $\int_0^t \mathrm{tr}(J)ds = \ln|\det\Phi(t, 0)|$, so the second term converges to $\Lambda$. By Theorem~\ref{thm:riccati} the left side converges to $\Lambda^+ = \Lambda - \Lambda^-$, so the third term converges to $-\Lambda^{-}$.
\end{proof}

The LE spectrum-splitting property stated in Corollary~\ref{cor:splitting} enables the explicit calculation of $\Lambda^-$ by tracking the one-half time averaged integral of the information matrix:
\begin{equation}\label{eq:negative-le-sum}
    \Lambda^- = -\lim_{t\to\infty}\frac{1}{2t}\int_0^t \mathrm{tr}(SW)ds.
\end{equation}
One could, in principle, calculate $\Lambda$ via Liouville's formula and then subtract $\Lambda^+$, calculated via Equation~\eqref{eq:riccati-limit}. However, Equation~\eqref{eq:negative-le-sum} provides a dedicated method of tracking $\Lambda^-$.

\subsection{Properties of Our Method}

Our Riccati ODE has several beneficial properties. First, its calculation requires only traces and matrix multiplications which are easily parallelizable operations on modern GPU hardware. Second, the square-root form of Equation~\eqref{eq:square-root-ode} guarantees that $S = BB^\top$ is symmetric and positive semi-definite for any real $B$. It is not possible for $S$ to drift from its manifold, so the system can be integrated with any standard solver, without projection or a structure-preserving integrator. Third, by Corollary~\ref{cor:splitting}, the two terms of $\dot h$ separately give the sum of all exponents and the sum of the negative exponents, at no additional cost. 









\section{RESULTS}

\subsection{Experimental Setup}

We evaluate our method on chaotic systems of increasing dimension: the Lorenz attractor \cite{lorenz2017deterministic} ($n=3$), the R\"ossler attractor \cite{rossler1976equation} ($n=3$), the hyperchaotic R\"ossler system \cite{rossler1979equation} ($n=4$), which has two positive exponents, and the Lorenz-96 \cite{lorenz1996predictability} model with $n \in \{10, 20, 40\}$. All methods are integrated with a fourth order Runge-Kutta integrator~\cite{hairer1993solving}. Our method integrates Equation~\eqref{eq:square-root-ode} with $W = \mathbf{I}$ and $B(0) = \mathbf{I}$. Simulations are run in double precision in JAX~\cite{jax2018github}.

We compare against three baselines. The well-established discrete QR method~\cite{wolf1985determining} re-orthonormalizes a full $n$-dimensional frame by QR decomposition at every step and serves as the reference. The discrete Riccati method \cite{shah2026controllable} propagates the recursion in Equation~\eqref{eq:forward-log-domain}. The continuous QR method~\cite{dieci_1997} integrates a differential equation for the orthonormal frame. Because this frame drifts off the Stiefel manifold, we run continuous QR in two configurations: with a projection back onto the manifold after every step, and without. Projection re-orthonormalizes the frame, which reintroduces the $O(n)$ sequential cost that the continuous formulation was meant to avoid (Table~\ref{tab:complexity}). Our method requires neither projection nor a specialized integrator.

\subsection{Accuracy}


Table~\ref{tab:results} reports estimates of $\Lambda^+$ and $\Lambda^-$ at $t = 10^4$ with step $\Delta t = 0.01$, averaged over four initial conditions. On every system, our method's estimates agree with the discrete QR reference across two orders of magnitude of $\Lambda^+$ from the weakly chaotic R\"ossler attractor to the strongly chaotic Lorenz-96 with $n=40$ dimensions. It also agrees with the discrete Riccati method, confirming that the continuous-time limit preserves the estimate. The hyperchaotic R\"ossler system has two positive exponents~\cite{wolf1985determining} and our method recovers their sum without knowledge of the unstable dimension. On this system the continuous QR baseline, even with projection, diverged on one of the four initial conditions.

\begin{table*}[t]
\caption{Estimates of $\Lambda^+$ and $\Lambda^-$ at time $t = 10^{4}$ with step $\Delta t = 0.01$, averaged over 4 initial conditions.}
\label{tab:results}
\centering
\begin{tabular}{lc>{\columncolor{gray!15}}cccc>{\columncolor{gray!15}}ccc}
\toprule
 & & \multicolumn{4}{c}{$\Lambda^+$} & \multicolumn{3}{c}{$\Lambda^-$} \\
\cmidrule(lr){3-6} \cmidrule(lr){7-9}
 & & \textbf{Continuous} & Discrete & Continuous & Discrete & \textbf{Continuous} & Continuous & Discrete \\
System & $n$ & \textbf{Riccati (ours)} & Riccati & QR (projected) & QR & \textbf{Riccati (ours)} & QR (projected) & QR \\
\midrule
Lorenz & 3 & $0.905$ & $0.905$ & $0.904$ & $0.904$ & $-14.571$ & $-14.571$ & $-14.571$ \\
R\"ossler & 3 & $0.072$ & $0.072$ & $0.072$ & $0.072$ & $-5.394$ & $-5.394$ & $-5.394$ \\
R\"ossler hyperchaos & 4 & $0.134$ & $0.134$ & diverged (1/4) & $0.134$ & $-24.836$ & diverged (1/4) & $-24.786$ \\
Lorenz 96 & 10 & $1.982$ & $1.984$ & $1.987$ & $1.978$ & $-11.982$ & $-11.987$ & $-11.978$ \\
Lorenz 96 & 20 & $4.954$ & $4.954$ & $4.953$ & $4.953$ & $-24.954$ & $-24.953$ & $-24.953$ \\
Lorenz 96 & 40 & $10.205$ & $10.205$ & $10.204$ & $10.203$ & $-50.205$ & $-50.204$ & $-50.203$ \\
\bottomrule
\end{tabular}
\end{table*}

\subsection{Stability Without Projection}

\begin{figure}
    \centering
    \includegraphics[width=\linewidth]{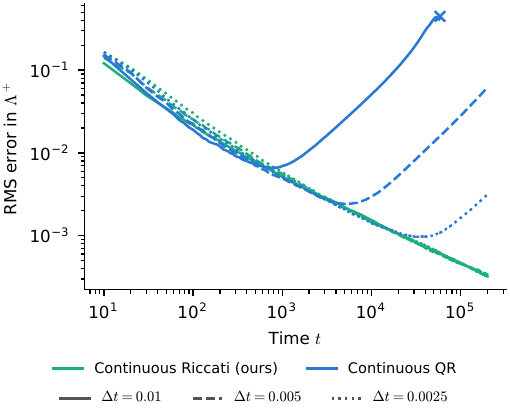}
    \caption{Degradation of continuous QR decomposition on the Lorenz attractor. The continuous QR algorithm is run without projection to illustrate that its orthonormal frame inevitably drifts off the Stiefel manifold. Error is measured against the discrete QR baseline.}
    \label{fig:qr-degredation}
\end{figure}

To compare the two continuous-time methods on equal footing, we run both on the standard Lorenz attractor~\cite{lorenz2017deterministic} without projection or a specialized integrator, for multiple time discretizations $\Delta t \in \{0.0025, 0.005, 0.01\}$ and 1000 initial conditions. Figure~\ref{fig:qr-degredation} shows the RMS error in $\Lambda^+$ across initial conditions, measured against the discrete QR reference. The error of our method decreases steadily regardless of the chosen step size. The error of unprojected continuous QR initially decreases, then grows once the frame drifts away from the Stiefel manifold. Smaller step sizes delay this divergence but do not prevent it. Our method does not drift from its manifold: the square-root form of Equation~\eqref{eq:square-root-ode} guarantees $S$ symmetric and positive semidefinite by construction, so it can be integrated over long horizons with an arbitrary off-the-shelf solver.

\subsection{Algorithmic Complexity}

Table~\ref{tab:complexity} provides details on the properties of each algorithm per step in terms of the complexity per step, the sequential operations, and whether or not the algorithm experiences manifold drift. All algorithms scale in $O(n^3)$ in system dimension since that is the complexity of matrix multiplication. However, this is not a bottleneck because matrix multiplication is trivially parallelizable on hardware accelerators such as GPUs. The real test of scalability is the time complexity of the sequential operations which cannot be parallelized (shown in the second column of Table~\ref{tab:complexity}). In principle, both continuous time differential equation methods can scale in $O(1)$ sequential operations when the continuous QR method is run without projection. However, as shown in Figure~\ref{fig:qr-degredation}, without projection continuous QR is not a reliable estimator, so it must be run with a projection step that forces it back to $O(n)$ in sequential operations. Our continuous Riccati method is the only one that runs in $O(1)$ sequential operations without requiring a special integration procedure.

\begin{figure}
    \centering
    \includegraphics[width=\linewidth]{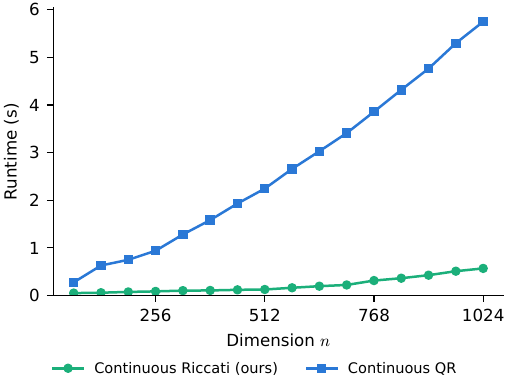}
    \caption{Empirical runtime of our continuous Riccati method compared with the continuous QR baseline on the Lorenz-96 attractor. Our method scales in almost constant time while the baseline scales linearly.}
    \label{fig:runtime-lorenz96}
\end{figure}

We demonstrate, empirically, in Figure~\ref{fig:runtime-lorenz96} the scaling properties written in Table~\ref{tab:complexity}. The Lorenz-96 attractor provides a convenient testbed for this experiment since the attractor can be run at arbitrary dimension. We show the empirical runtime (in seconds) over $1000$ steps executed on a NVIDIA H100 GPU. As theory predicts, the runtime for continuous QR with projection scales linearly with system dimension whereas our continuous Riccati method's runtime is almost flat across dimensions. Our method's runtime slowly increases at the higher dimensions, which we attribute to the matrix products saturating the GPU.

\section{DISCUSSION}

The Lyapunov spectrum governs how a dynamical system produces and dissipates information. Its positive and negative partial sums are of particular importance because they summarize the unstable and stable subspaces of the dynamics. $\Lambda^+$ is the rate at which information is produced along expanding directions, and $\Lambda^-$ is the rate at which it is dissipated along contracting ones. Together they set fundamental limits on how agents can perceive and act in their environments. Optimal controllers and estimators must regulate the positive part of the spectrum: the former by preventing perturbations along unstable directions from growing, the latter by using measurements to reduce uncertainty along them.

\subsection{A Control-Theoretic View of Lyapunov Exponents}

In this work we introduced a method that computes $\Lambda^+$ and $\Lambda^-$ directly. Existing methods are built on the geometry of tangent frames and QR decompositions. Ours is derived from optimal control theory, through the Riccati equations that govern control and estimation. The quantity it propagates has a direct interpretation: $h$ is the log-determinant of the covariance of an uncorrected belief about the state, and Theorem~\ref{thm:riccati} shows that it grows at rate $2\Lambda^+$. The rate at which an agent loses knowledge of the state is therefore exactly the rate at which the system produces information.

The information matrix $S$ is the quantity that optimal estimators work with directly. Corollary~\ref{cor:splitting} shows that it also encodes the negative part of the spectrum. The same equations that an optimal agent solves to perceive and act thus carry, as a by-product, a complete account of information production and dissipation in the environment. We view this connection as reinforcing the idea that an agent must be aware of, and contend with, the information produced and dissipated by its environment in order to achieve optimal perception and behavior.

\subsection{Practical Benefits}

Beyond these theoretical insights, our method offers practical advantages as an estimation tool since it is efficient and parallelizable. Its right-hand side consists only of matrix products and traces, which are highly parallelizable on modern hardware. Each step therefore requires $O(1)$ sequential operations, compared with $O(n)$ for QR-based methods that re-orthonormalize their frame (Table~\ref{tab:complexity}). Figure~\ref{fig:runtime-lorenz96} confirms this empirically: the runtime of our method is nearly flat in system dimension, while projected continuous QR grows linearly.

It is numerically stable. The square-root form in Corollary~\ref{cor:square-root} guarantees that $S$ remains symmetric and positive semi-definite for any real factor $B$. There is no constraint manifold for the state to drift from, so the system can be integrated with any off-the-shelf ODE solver alongside the dynamics. Continuous QR, by contrast, must either use a specialized integrator or be projected back onto the Stiefel manifold. Figure~\ref{fig:qr-degredation} shows that without projection its frame drifts and its estimate degrades, and that smaller step sizes delay but do not prevent this.

It requires no prior knowledge of the spectrum. QR methods must track at least as many directions as there are positive exponents, a number that is generally unknown in advance. Our method returns $\Lambda^+$ directly as a scalar, as demonstrated on the hyperchaotic R\"ossler system with two positive exponents. It also returns $\Lambda^-$ at no additional cost.

It is accurate. Across all systems tested, from the weakly chaotic R\"ossler attractor to Lorenz-96 with $n = 40$, our estimates of both $\Lambda^+$ and $\Lambda^-$ agree with the discrete QR reference to within 0.2\% (Table~\ref{tab:results}).

\subsection{Limitations and Future Work}

Our method computes the partial sums $\Lambda^+$ and $\Lambda^-$ rather than individual exponents. Applications that need the full spectrum or the Lyapunov vectors still require QR-based methods. In addition, parallelism removes the sequential bottleneck but not the total work: each step still requires $O(n^3)$ operations and $O(n^2)$ memory for the dense factor $B$. Reaching much larger systems will require exploiting structure in $B$, such as sparsity or low rank~\cite{evensen1994sequential}.

With such extensions, the efficiency and stability of our method may open the door to estimating $\Lambda^+$ and $\Lambda^-$ in high-dimensional systems where QR-based methods become prohibitive, such as climate and weather models \cite{vannitsem2017predictability} or large-scale neural simulations \cite{korn2003there, einevoll2019scientific}. More broadly, we hope this work encourages further use of the tools of optimal control and estimation for understanding information production and dissipation properties in dynamical systems.





\bibliographystyle{IEEEtran}
\bibliography{refs}


\end{document}